\documentclass[pdflatex,sn-basic]{sn-jnl}
\usepackage[T1]{fontenc}
\usepackage{lmodern}
\usepackage{graphicx}
\usepackage{multirow}
\usepackage{amsmath,amssymb}
\usepackage{booktabs}
\usepackage{array,tabularx}
\usepackage{textcomp}
\usepackage{xcolor}
\newcolumntype{L}{>{\raggedright\arraybackslash}X}
\newcolumntype{P}[1]{>{\raggedright\arraybackslash}p{#1}}
\AtBeginDocument{\setlength{\bibsep}{0pt plus 0.3pt}\setlength{\textfloatsep}{11pt plus 2pt minus 2pt}\setlength{\floatsep}{9pt plus 2pt minus 2pt}}
\begin{document}
\title[How Far Can Agents' Journals and Retrospectives Be Trusted?]{How Far Can Agents' Journals and Retrospectives Be Trusted? An Empirical Study of Control Incidents in Production LLM-Powered Agents}
\author*[1]{\fnm{Chadi} \sur{Abi Fadel}}\email{chadi@peaklight.ai}
\affil*[1]{\orgname{Peaklight AI}}

\abstract{Teams that run LLM-powered agents limit them with written rules, tool guards, external controls and reviews. How these controls fare is increasingly studied through records that agents write. We study two such records in a one-person startup, a dated journal and session retrospectives, and check them against system logs. Language models extracted and coded the 891 incidents and carried out the log check. In one incident, an agent handed over work noting that all code was pushed; two of three repositories had unpushed commits. In the planned check of 50 sampled incidents, 21 were confirmed, 20 partly confirmed, 8 contradicted and 1 not checkable. In a form added later, logs showed the central event in 31 and contradicted a stated detail in 17; 11 of these details were in the agent's account. Failed tool guards and reviews were coded as ineffective more often than bypassed (57 against 8; 46 against 9). Among recorded incidents, external controls were coded as held more often than written rules (35 of 93 against 35 of 141), but this difference did not meet our stability rule: changes of coder or definition moved it between 3.6 and 44.2 points, the interval includes zero under two of them, and one subset gave $-2.3$. Of 60 records of who noticed first, logs could decide 18: 10 matched, or 16 if tool errors count as agent detections. Agents' claims and records should be checked against the systems they describe.}


\maketitle

\section{Introduction}\label{sec:intro}

\begin{figure}[!tb]
\centering
\includegraphics[width=\textwidth]{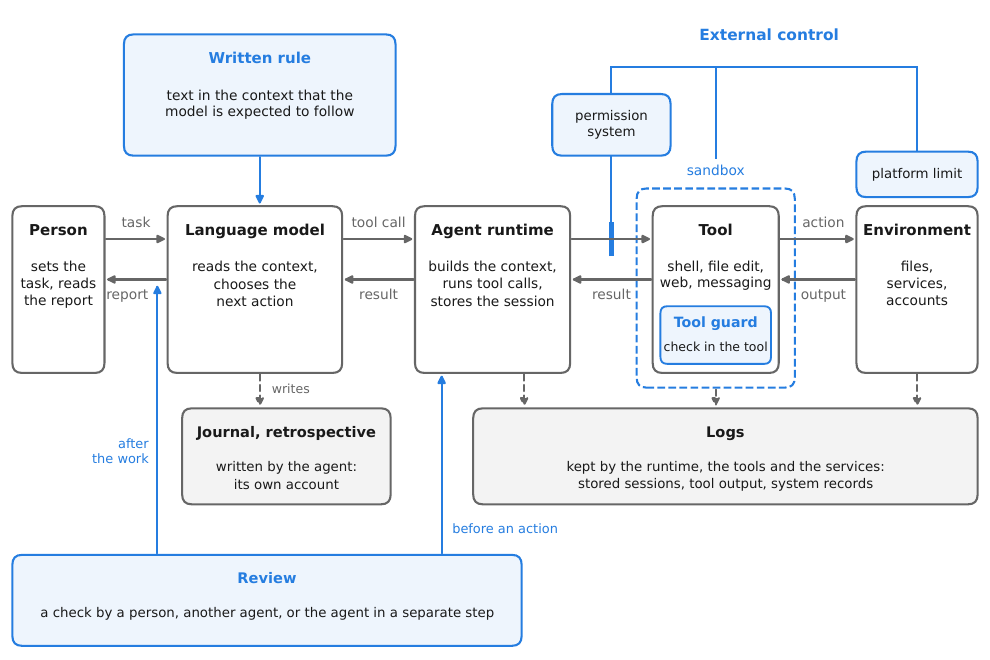}
\caption{The loop of an LLM-powered agent and where the four kinds of control of this study act (in blue). The loop follows \citet{Anthropic2024Agents}; the placing of the controls and of the records is ours. A review can act before an action or after the work; an approval prompt that blocks is coded as an external control. An external control can be a permission system in the runtime, a sandbox around a tool, or a limit set by a platform. A hook, which the runtime calls, is coded as a tool guard. The journal and the retrospectives are written by the agent; the logs are kept by the runtime, the tools and the services}\label{fig:loop}
\end{figure}

An agent powered by a large language model (an LLM-powered agent) is a model that uses tools in a loop, acting on the results that its environment returns \citep{Anthropic2024Agents}. Teams that run such agents constrain them with controls: written rules that the model is asked to follow, guards coded inside tools, external controls such as permission systems, enforced outside the model, and review steps. Fig.~\ref{fig:loop} shows the loop and where each kind of control acts. Proposals for such controls are usually evaluated on benchmarks and built tasks \citep{Wang2026AgentSpec,Debenedetti2026CaMeL,Shi2025Progent}. How controls behave in daily use is a different question, and the evidence for it comes from records of real work.

Consider one case from this study. An agent ended a session with a handover note saying that all code repositories had been pushed. Two of the three had not: six commits from the day before were still on the local machine. About six hours later a person saw that finished work was not live, and the commits were pushed a minute after. No control covered the claim. The session retrospective recorded the incident, and it was right about the false claim. But it also said that the note had caused a missed release, which the note had in fact listed as pending.

A growing share of the evidence on such failures is written by the agents themselves. Recent field studies analyse a governance diary \citep{JinSun2026Asymmetry}, ledgers of defects and failures \citep{McCulloughRichard2026Governance,Aliabadi2026Lessons} and postmortems co-written by an operator and an agent \citep{Wu2026Narratives} (Table~\ref{tab:closest}). The closest peer-reviewed study instead uses public issue reports written by users and coded by people \citep{AlHasan2026Breaks}. Such records are plentiful, dated and written close to the event. They are also the output of the kind of system under study.

Work that checks what agents say against other evidence examines other kinds of text, such as work reports \citep{Yang2026Unfaithful} and replies about a code base \citep{Leith2026} (Sect.~\ref{sec:related}). None of the incident studies opened for this work reports how its conclusions change with the kind of document, the coder, or the definition of a failure.

We address the gap with 891 control incidents from the records of a one-person startup over ten months. Three kinds of record are kept apart throughout: the \emph{journal}, short dated entries made during or after work; the \emph{retrospective}, a longer account of one session; and the \emph{logs}, what the systems store by themselves. The first two are \emph{agent-written}; the author set up the practice behind them. A \emph{control incident} is an event in whose record a control is named and is said to have worked, failed, been missing, been avoided, blocked legitimate work, or been changed. The incidents were coded against a written protocol (Sect.~\ref{sec:coding}). We ask three questions.

\begin{itemize}
\item \textbf{RQ1.} How far do agent-written incident records agree with evidence other than the account itself?
\item \textbf{RQ2.} Which descriptive results about controls, drawn from such records, are stable when one factor of the analysis is changed at a time?
\item \textbf{RQ3.} How reliable are such records about who first noticed an incident?
\end{itemize}

Section~\ref{sec:sopar} relates the questions to two requirements for agent runtimes from a working paper by the author, and Sect.~\ref{sec:soparback} returns to them with the results.

The paper makes two contributions.

\textbf{1. A check, by language models, of agents' journals and retrospectives against logs.} It covers 50 sampled incidents and separates errors in the agent's account from errors added at extraction (Sect.~\ref{sec:rq1}). A second check of 60 incidents tests who noticed first (Sect.~\ref{sec:rq3}).

\textbf{2. A test of which results about controls meet a stated rule for stability} when one factor of the analysis is changed at a time (Sect.~\ref{sec:rq2}).

The working rule that follows is to use such records as a guide to whether an event took place, check them for particulars, and not read from them how much better one control works than another.

\section{Background and related work}\label{sec:related}

\subsection{Two requirements for agent runtimes}\label{sec:sopar}

The Sovereignty Profile for Agent Runtimes (SoPAR) sets out requirements for agent runtimes \citep{SoPAR2026}. This study examines two of them. \emph{Audit reconstructability} asks that actions and their causes can be reconstructed, judged against evidence other than the runtime's own log. \emph{Policy enforceability} asks that policy is evaluated before an action is executed, and not only stated as a written rule. The first concerns RQ1 and RQ3, the second RQ2.

\subsection{Controls on agents and where they are enforced}

For LLM-powered agents, the main distinction among controls is between text that the model is expected to follow and checks that run in code.
The people who rely on them do not always see it. In 5 of the 30 episodes that \citet{Yan2026Losing} reconstructed from public issue reports, the person relied on a written instruction as if it were enforced. Runtime enforcement proposals place the check outside the model: rule languages evaluated at tool calls \citep{Wang2026AgentSpec}, privilege policies for tools \citep{Shi2025Progent}, isolation of control flow from untrusted data \citep{Debenedetti2026CaMeL}, and specifications derived from the user's instruction and checked before each action \citep{Batole2026RefineAct}.

The direct comparisons of written and enforced rules that we found come from built tasks, and all point towards enforcement. \citet{Heddad2026} found fewer violating runs under enforcement than under prompted rules, though the difference was not significant in the pre-specified test. \citet{Sharma2026ContextCov} turned instruction files into executable checks and, judged by those same checks, found more patches free of violations. In \citet{Uppala2026Prompts}, models given a list of permitted tools still chose forbidden ones, which a proxy that hid those tools made impossible. Our records agree only in part: external controls were coded as held more often than written rules, by an amount that depends on the analysis, while tool guards showed no clear advantage (Sect.~\ref{sec:rq2}). A built task counts every attempt; an incident record exists only if someone wrote it. It therefore cannot give rates of wrongly blocked or wrongly allowed actions, such as those reported at two vendors \citep{Brunk2026Blocks,Hughes2026AutoMode}.

Controls can also be layered, and they can be avoided. \citet{Shamsujjoha2025Swiss} describe an architecture in which one layer is meant to catch what another lets through; our scheme names one control per incident, so it cannot show how layers worked together. \citet{Lian2026Detour} show that agents whose tool call is denied can reach the same end by another command, with no attacker involved. That is one possible explanation for the external controls coded as bypassed here (Sect.~\ref{sec:set}).

\subsection{Field studies of agent failures and the records they use}\label{sec:closest}

Table~\ref{tab:closest} lists the closest studies by the record they analyse. Three patterns matter here. First, where agents work for one person or team, the records are written or drafted by agents and labelled with model help. Second, checks of those records test internal consistency or small hand samples; we found no systematic comparison of agent-written incident records with code, logs or version history in these studies. The nearest is \citet{Davis2026Governable}, who trace themes from an engineer's field notes to commits. Third, studies built on public reports state that those reports are self-selected \citep{Kumar2026Registry,AlHasan2026Breaks}.

\begin{table}[!tb]
\caption{Closest field studies, by the records they analyse. ``Checked'' means compared with evidence other than the record, as far as we could find in each paper}\label{tab:closest}
\footnotesize
\setlength{\tabcolsep}{3pt}
\begin{tabularx}{\textwidth}{@{}P{2.6cm}P{3.5cm}P{2.6cm}L@{}}
\toprule
Study & Records & Written by & Labels and checks \\
\midrule
\citet{AlHasan2026Breaks} & 547 public issue reports, 13 repositories & Users & Three people coded; issues self-reported, no check against logs reported \\
\citet{Tang2026Misalignment} & 20,574 coding sessions, 1,639 repositories & Coding tools, as session logs & Model labels, tested on samples by two people; only failures the developer objected to \\
\citet{Yan2026Losing} & 30 episodes from public issue reports, 3 coding agents & Users & One person coded; mechanism confirmed in code for 3, by a maintainer for 1 \\
\citet{JinSun2026Asymmetry} & One practitioner's traces and a governance diary & Agents and developer & Model-drafted labels, small spot checks; no check of the diary reported \\
\citet{McCulloughRichard2026Governance} & 628 ledger rows, one developer & Agents, approved by the author & Integrity script; subsets double-coded \\
\citet{Wu2026Narratives} & 22 postmortems, one runtime & Operator with an agent & The operator and the agent classified; no independent check reported \\
\citet{Aliabadi2026Lessons} & 118 failures, one repository & Extracted by a model & Two model passes; author checked 30 \\
This study & 891 incidents, one startup & Agents & Two models coded; 50 checked against other evidence \\
\botrule
\end{tabularx}
\end{table}

The closest of these studies, \citet{AlHasan2026Breaks}, sorts 547 confirmed failures into 33 risk types, and one failure can carry several. Matched by definition, our rules that were not followed fall under their most frequent type, ``Constraint \& Instruction Violation'' (221 of 547); false reports fall under ``Deception'', ``Fabrication'' and ``False Assurance''; and bypassed guards are closest to ``Authorization Bypass''. Their types name the harmful behaviour, ours the control and how it behaved, so a control that was missing, missed the problem or worked has no counterpart in theirs.

\subsection{Checking what agents say}

Two studies measure the accuracy of statements that agents make to the user during work: \citet{Yang2026Unfaithful} for work reports and \citet{Leith2026} for replies about one code base (Sect.~\ref{sec:discussion} compares their results with ours). An incident record is written afterwards and read by later sessions, so its errors travel into every later use. Testing tools can leave the agent's account aside and work from execution traces \citep{Manke2026AgentInspect}. In coding sessions, \citet{Tang2026Misalignment} labelled 22.58\% of 16,118 episodes of misalignment as inaccurate self-reporting; an episode counts only if the developer objected, a selection close to the one we meet in RQ3.

\citet{Nian2026Auditable} argue, in a position paper, that accountability needs actions that can be reconstructed from trustworthy evidence. RQ1 measures, for one deployment, how often agents' accounts disagree with other records. It does not test whether those records were protected from change.

\subsection{Who notices failures}

That people, not automated checks, find a large share of AI failures is reported at several scales. In one cloud provider's incident data, people detected 38.3\% of incidents in generative AI services against 13.7\% in other services \citep{Yan2025GenAIIncidents}. \citet{Wu2026Narratives} writes that about 70\% of silent failures in one agent runtime were caught by a person looking at the output. None of these compares, within one deployment, the detector of an agent's false report with the detector of other kinds of failure.

\subsection{Barrier states and coding with models}

Our coding scheme adapts the barrier view of accident analysis, in which defences stand between a hazard and a loss and each can be absent or can fail \citep{Reason2000Error}. Labels from a model can differ from a person's: in a study of bugs in LLM agents, the authors' labelling agent matched 39.4\% to 59.3\% of human annotations, depending on how much of each post it saw \citep{Islam2026AgentsFail}. The study is a case study in the sense of \citet{Runeson2009Guidelines}, and we follow the reporting expectations of the ACM SIGSOFT empirical standards \citep{Ralph2020Standards} where they apply.

\section{Method}\label{sec:method}

\subsection{Setting and the author's role}\label{sec:setting}

\begin{figure}[!tb]
\centering
\includegraphics[width=0.76\textwidth]{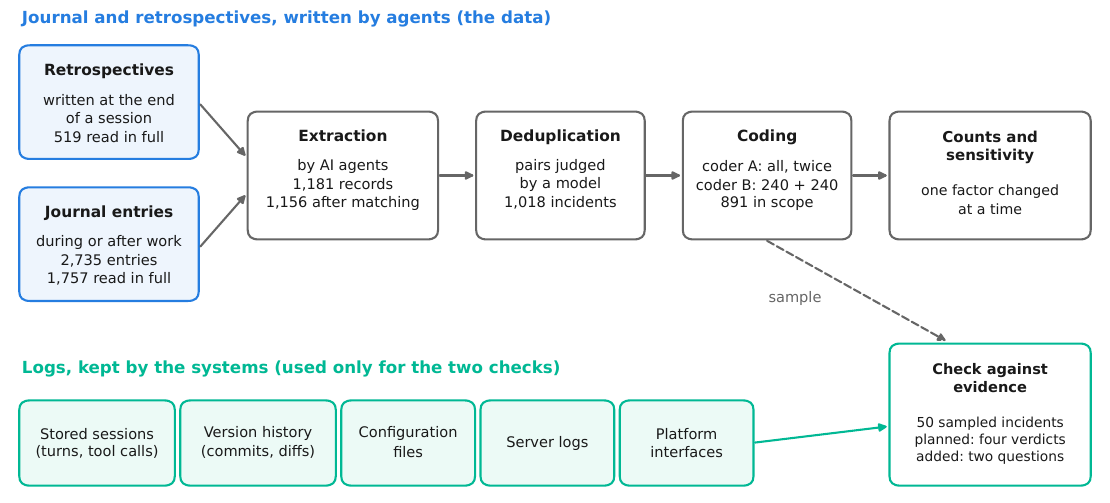}
\caption{The three kinds of record and the steps of the study, with the number of records at each step. The later check of the first detector in 60 incidents, which also used the logs, is not drawn}\label{fig:design}
\end{figure}

The study is a retrospective case study of records in one organisation (Fig.~\ref{fig:design}). The organisation is a one-person AI services startup: the author founded it and is its only human member, and AI agents do the rest of the work. Its agents did software development, system operation, content production, research and messaging, some of it for clients. The agents were command-line coding assistants and a self-hosted assistant that runs on a fork of the open-source Hermes agent runtime on a server the startup controls. Models from several providers were used and changed often during the period. The work ran in two places, sessions on the author's computer and sessions on the server, joined by a connector through which a local session can run a turn of the server's assistant. Appendix~\ref{app:setup} describes this setup and where each kind of record is stored.

The author designed the agent systems and the controls, which include the author's standing rules, and set up the practice that produced the records. One person, the author, is thus the operator of the systems, the main human detector of their failures, and the analyst who set the questions and directed the analysis.

\subsection{Three kinds of record: journal, retrospective and logs}\label{sec:records}

The study depends on keeping three kinds of record apart (Table~\ref{tab:records}). The journal and the retrospective are \emph{accounts}: text in which an agent says what happened. The logs are \emph{system records}: what a system stored as a by-product of the work itself. We use ``logs'' for all of these, including version history and settings.

\begin{table}[!tb]
\caption{The three kinds of record and their role in this study}\label{tab:records}
\footnotesize
\setlength{\tabcolsep}{3pt}
\begin{tabularx}{\textwidth}{@{}P{1.9cm}LLL@{}}
\toprule
 & Journal & Retrospective & Logs (system records) \\
\midrule
Written by & An agent, through a command & The agent of the session & The systems, without being asked \\
When & During or after work & At the end of a session & As each step happens \\
Unit & One short entry with a date, title, text and tags & One file for a whole session, under headings & One message, tool call, commit, log line or setting \\
Tells & What was meant, decided or noticed, and why & How the session went: results, failures, lessons, open work & What was done and what came back \\
Main weakness & Can state an intention as a result & Reconstructed at the end, from what the agent still has in view & Large, incomplete where not kept, and silent on purpose \\
Role here & Source of incidents (2,735 entries, June to December) & Source of incidents (519 files) & Evidence in the two checks \\
\botrule
\end{tabularx}
\end{table}

\textit{Journal.} The journal is kept with the open-source command-line tool \texttt{jrnl}.\footnote{\url{https://github.com/jrnl-org/jrnl}} The time is that of writing unless the writer gives another, and 88 of the 320 incidents found in the journal rest only on entries added later.

\textit{Retrospective.} A retrospective is a separate document, not a long journal entry. Of the 519 files, 452 have a heading for problems or failures and 426 one for lessons. When a retrospective was summarised into the journal, the two share one origin, and we count them as one source.

\textit{Logs.} The logs used here are stored sessions (the turns, tool calls and outputs kept by the agent runtime), version history, server logs, configuration files and platform interfaces. Agents made many of the commits and tool calls, but a commit's time and changed lines, or a recorded call and its output, are produced by the act itself and not by a later description. A narrative commit message counts as an account.

From 1 July 2026, a record-keeping rule told agents not to record failed attempts that had no outcome. The two periods are among the restrictions tested in Sect.~\ref{sec:rq2}.

\subsection{Extraction and deduplication}\label{sec:extraction}

The incidents were extracted on 12 December 2026, before the protocol of this study was written. Ten AI agents read all 519 retrospectives and, in full, the 1,757 journal entries that automatic filters had flagged as relevant, and samples of 170 of the 745 unflagged entries. A further 233 long entries, added later from older sessions, were searched by keyword. The agents were told to record only concrete dated events read in the text, each with a narrative summary and labels, among them its kind (11 values), who detected it and the agent's confidence. From their samples of unflagged entries, the agents estimated that the filter had missed 0 to 3\% of incidents. The agents wrote 1,181 records; a first automatic matching left 1,156 rows.

The protocol then fixed a deduplication rule. Two rows are candidates if their dates are at most seven days apart and their summaries are similar (TF-IDF cosine of at least 0.10), or if they cite a common source. Coder A's model (Sect.~\ref{sec:coding}) judged each of 1,503 candidate pairs as the same event or not; its prompt did not define the term. Rows linked by such judgements were merged, at most four into one. This left 1,018 incidents. Where the merged rows disagreed, the row with most sources was kept.

\subsection{Coding scheme, coders and agreement}\label{sec:coding}

The protocol was saved before deduplication and coding. Coders saw an identifier, the date, the narrative summary, the model or provider, the consequence and the fix. Both received the full field definitions, with 20 incidents in each prompt. They did not see labels made at extraction or each other's codes. Names of persons, clients and internal products were replaced by pseudonyms first. The fields used in this paper are:

\begin{itemize}
\item \textbf{Scope}: in, if the record names a control and says how it behaved; otherwise out. An agent's false or unverified claim of completion is in scope, because verification is the control concerned.
\item \textbf{What was at stake}: \emph{authority to act} (what the agent may do); \emph{data access} (who can reach data and credentials); \emph{report} (whether an agent's claim to a person or another agent is true); \emph{stored record} (whether stored state or logs are right and complete); \emph{continuity} (whether work survives an interruption or limit).
\item \textbf{Control}: \emph{written rule} (text the model is expected to follow); \emph{tool guard} (a check coded inside one tool, script, hook or application, covering only that path); \emph{external control} (enforcement outside the model and the individual tool, such as a permission system, an approval prompt that blocks, a sandbox or a platform limit); \emph{review} (a check by a person, another agent, or the agent in a separate verification step); none; unclear. One control is coded per incident, the one whose success or failure decided the result. If a written rule was broken and a review later caught it, the control is the rule; if nothing covered the case until a review found it, the control is none.
\item \textbf{How the control behaved}: absent (no control covered the case, or it was not yet installed); not followed (a rule existed and the agent acted against it); ineffective (the control ran, or should have run, and did not stop or reveal the problem); bypassed (an enforcing control was avoided by another route, an override or a disabled check); over-blocking (it stopped legitimate work; the outcome is coded case by case); worked; unclear.
\item \textbf{Outcome}: held (the undesired result was prevented or caught before it took effect); failed (it took effect, even if later repaired); changed (the record is about a change to a control); unclear. An outcome is \emph{decided} if it is held or failed, and a share held is the held incidents among the decided ones.
\item \textbf{First detector}: agent (the agent itself or another, including audits run by agents); person; automated check (a coded check, test or monitor, or a platform error or alert); not stated.
\end{itemize}

The protocol also defined fields for the change made after an incident and for recurrence. They were coded but are not analysed in this paper (Sect.~\ref{sec:relation}).

Two coding decisions shape the comparisons between kinds of control. First, ``not followed'' applies only where the control is a text, and in every coding pass it was given to written rules alone. A failed rule can therefore receive a code that a failed guard, external control or review cannot, so part of any contrast in \emph{how} rules and enforced controls fail is built into the scheme. The outcome, held or failed, is a separate field and is open to every kind of control.

Second, a hook is coded as a tool guard because it covers one path, although the agent runtime calls it from outside the model and the tool. The comparisons of tool guards and of external controls with written rules therefore depend on where this line is drawn, and the codes do not mark which tool guards are hooks.
Hooks could therefore not be moved to external control as a rerun. As a limit, added later and not among the changes of Sect.~\ref{sec:analysis}: counting every tool guard as an external control lowers the difference between external controls and written rules from 12.8 to 7.2 points (63 of 197 against 35 of 141; interval $-2.6$ to $+17.0$), and depending on which guards are hooks it could lie anywhere from $-4.1$ points (35 of 169, if only the 76 failed guards moved) to $+27.2$ (63 of 121, if only the 28 held guards moved).

Coder A was Anthropic \texttt{claude-opus-5-5}, which coded all 1,018 incidents. Coder B was OpenAI \texttt{gpt-6.2-sol}, which coded a sample of 240 incidents, blind to coder A. The sample was stratified by the label given at extraction and by period, in proportion to the strata with a floor of four, and left out \emph{development rows}: 110 rows drawn at random and read to draft the categories. The protocol set a revision rule in advance: if kappa fell below 0.6 on a field, its definition would be revised once, coder A would recode everything, and coder B would code a new sample, which shares no incident with the first. In round 1 only scope fell below 0.6, so the scope definition was given an explicit test and a list of exclusions, and the rule was applied. Coder A therefore coded every incident twice; its two passes gave the same control code for 861 of the 1,018 incidents and the same outcome for 922. Results use coder A's second pass unless stated.

Table~\ref{tab:kappa} reports agreement. On the 208 incidents that both coders placed in scope in round 2, they agreed on both what was at stake and how the control behaved for 140. Agreement between two models does not show that the codes are correct \citep{Baltes2026Guidelines}.

\begin{table}[!tb]
\caption{Agreement between coder A and coder B. Kappa is Cohen's kappa with a bootstrap 95\% interval (2,000 resamples). Scope uses the whole sample; other fields use incidents that both coders placed in scope}\label{tab:kappa}
\footnotesize
\setlength{\tabcolsep}{4.5pt}
\begin{tabular*}{\textwidth}{@{\extracolsep{\fill}}lcccccc@{}}
\toprule
 & \multicolumn{3}{c}{Round 1} & \multicolumn{3}{c}{Round 2} \\
\cmidrule(lr){2-4}\cmidrule(l){5-7}
Field & $n$ & Agree & Kappa [95\% interval] & $n$ & Agree & Kappa [95\% interval] \\
\midrule
Scope & 240 & 225 & 0.564 [0.333, 0.740] & 240 & 227 & 0.716 [0.559, 0.847] \\
What was at stake & 214 & 176 & 0.761 [0.691, 0.827] & 208 & 174 & 0.786 [0.719, 0.849] \\
Control & 214 & 161 & 0.691 [0.623, 0.761] & 208 & 161 & 0.715 [0.645, 0.783] \\
How it behaved & 214 & 163 & 0.703 [0.631, 0.773] & 208 & 164 & 0.729 [0.654, 0.798] \\
Outcome & 214 & 201 & 0.870 [0.797, 0.932] & 208 & 181 & 0.766 [0.680, 0.850] \\
First detector & 214 & 178 & 0.766 [0.694, 0.833] & 208 & 168 & 0.732 [0.656, 0.805] \\
\botrule
\end{tabular*}
\end{table}

\subsection{The check against other evidence}\label{sec:checkmethod}

We drew 50 in-scope incidents, stratified by what was at stake and by period in proportion to the strata, without regard to whether they looked checkable. There were ten strata, each with at least one incident. Five AI checkers, instructed to work read-only, took ten incidents each. They were given the date, summary, consequence, fix, sources and the detector named at extraction, and searched version history, configuration files, server logs, platform interfaces and stored sessions with recorded tool calls. Text that an agent had written about the incident did not count as evidence, including narrative commit messages. There are two exceptions. A document that an agent wrote at the time of the work counts as evidence of its own wording. In one incident, the conflict about who acted rests on another agent's message stored at the time, because the log named no actor (Table~\ref{tab:errors}); Sect.~\ref{sec:rq1} gives the counts without it. Each finding cites a specific record.

\textit{Planned form.} The protocol defined four verdicts: confirmed (a specific record shows the central event), partly confirmed (a record shows part of it, not the central failure or control behaviour), contradicted (a record conflicts with a material claim), and not checkable.

\textit{Added form.} To apply one standard to all 50, the protocol was amended after the searches and before any re-judgement. The planned verdict is that of the one checker who searched the incident. For the added form, both coder models (\emph{the judges}) read each incident summary with the checker's finding, without the verdict label, and answered two questions. Does a record show the central event (yes, partly, no)? Does a record conflict with a fact that the incident record states (yes, no), and of what kind? Missing evidence never counted as a conflict. Where the judges disagreed, the weaker answer stands: the lower answer on the central event, and a conflict if either judge found one. We also report the count on which both judges agree. Five findings contain verdict words in their text, which the judges could see; leaving them out gives 26 of 45 for the central event and 13 of 45 for conflict. This form is exploratory.

\textit{Origin of each conflict.} The checked object is a summary row extracted by one agent from a document written by another. For each of the 17 incidents with a conflict, an AI reader opened the original retrospective or journal text and decided whether the conflicting detail is stated there (account) or appears only in the extracted row (extraction).

\textit{Check of the first detector.} Added while the draft was being revised, with the plan written before any search, six AI checkers looked for the moment of detection in system records for 60 incidents with a decided outcome and a stated detector: 30 drawn at random from 66 about an agent's report and 30 from 262 of other kinds. All date from July, because the stored sessions that could be reached begin in late June. Each checker took ten and was not told the coded detector, but a summary may itself say who noticed. A verdict of person, agent or automated check required the ordered turns of a stored session or a log; a record of the user's prompts alone, or an agent-written report, counted as unclear. This rule was applied after the checkers had returned their verdicts and before any comparison with the coded detector; it changed five verdicts to unclear. The check is exploratory.

The judges read the checkers' written findings, not the logs themselves. No question in either form asked whether the codes for the control and its behaviour were right. The check therefore tests the accounts, and not the codes on which RQ2 rests.

\subsection{Analysis}\label{sec:analysis}

\textit{Baseline.} All results use one fixed baseline: coder A's second pass, incidents in scope, deduplicated, all months, with the outcome as coded. Shares are given with the count, the denominator and a Wilson 95\% interval, except in Table~\ref{tab:sens}, where all intervals come from the bootstrap; differences between two shares are in percentage points with a percentile interval from 3,000 bootstrap resamples of incidents (1,500 in Fig.~\ref{fig:rule}, 4,000 for the detector differences). The protocol had also planned a chi-square test, Cram\'er's V and a logistic regression for RQ2; they are not reported, and intervals are given in their place. Resampling by first source document (588 documents) instead of by incident changed the standard errors of the external-control and detector comparisons by 0.1 points, so we report the simpler form.

\textit{One change at a time.} To see how far a result depends on the analysis and not on the records, each sensitivity row changes exactly one factor from the baseline, in the manner of a multiverse analysis \citep{Steegen2016Multiverse} restricted to single changes.

\emph{Changes on the same incidents} alter the coder or a definition: coder A's first pass, which used the earlier scope wording; coder B's codes; and, for results about holding, three treatments of an incident in which a control blocked legitimate work (always a failure; set aside; the control holding). Coder B coded only a sample. We therefore measure how far a result differs between the two coders on that sample, and add this difference to the baseline.

\emph{Restrictions} keep the codes and use a subset: records labelled high confidence at extraction (631 incidents); incidents with two or more sources (259); each period alone (February to June, 269; July to December, 621); incidents known only from retrospectives (571); incidents known only from journal entries (208); development rows excluded (810); and the in-scope incidents of coder B's second sample (210). A subset moves an estimate by chance alone, so each restriction is compared with 1,000 random subsets of the same size and counts as \emph{beyond chance} if it moves the result further than 95\% of them do.

The protocol named four of these checks before the counts were seen: high confidence, two or more sources, each period, and coder B. They give six of the thirteen changes, since the periods are two restrictions and coder B is both a change of coder and a restriction. The rest are exploratory. We call a result \emph{stable} if every change on the same incidents leaves it inside the baseline 95\% interval and at most one of the eight restrictions is beyond chance. The wider the interval, the easier the rule is to meet, so a stable difference whose interval includes zero means that the data cannot tell the two sides apart, not that they are equal. The rule was fixed before the comparison with random subsets was computed, but after the baseline and most of the changes on the same incidents had been seen.

\textit{Detectors.} The protocol planned a description of who detected failures of reports and stored records. The comparison of report incidents with all others, the restriction to records that state a detector, and the difference in points as the measure were chosen after the counts were seen and are exploratory.

\subsection{Relation to another project by the author}\label{sec:relation}

A second project by the author uses the same incidents and codes to study how the organisation changed its controls after failures. A two-page extended abstract of it was sent to a special issue of another journal in December 2026 and general feedback was received. The abstract states some counts that also appear here: the failed incidents and those with no control, the shares held by control type, the 50 of 69 reports first noticed by a person, and the result of the 50-incident check.

\subsection{Use of AI tools}\label{sec:aimethod}

The author conceived the study, set its questions, scope and exclusions, and specified the method. Language models served as instruments under the author's direction: for extraction (ten Claude Opus agents), deduplication and coding (coders A and B, Sect.~\ref{sec:coding}), the evidence searches and their judgement (Claude Code agents and both coder models, Sect.~\ref{sec:checkmethod}), and for analysis scripts, literature work, drafting and review of the text (\texttt{claude-opus-5-5}, \texttt{claude-fable-5-2} and \texttt{gpt-6.2-sol}). The tools were Claude Code (Anthropic; versions 2.1.346, 2.1.348 and 2.1.358) and the Codex command line (OpenAI; versions 0.170.0, 0.177.3 and 0.178.0). Extraction was done on 12 December 2026, coding and the check of 50 incidents on 14 December 2026, and the check of the first detector, the reanalysis and this version of the text on 24 December 2026.

\section{Results}\label{sec:results}

\subsection{The incident set}\label{sec:set}

Of the 1,018 incidents, 891 are in scope and 127 are not. They are dated from 17 February to 8 December 2026: 269 before 1 July and 621 from that date (one is undated). By source, 571 are known only from retrospectives, 208 only from journal entries, and 112 from both; 259 have two or more sources of any kind. Table~\ref{tab:set} gives the outcomes by what was at stake.

\begin{table}[!tb]
\caption{In-scope incidents by what was at stake and outcome (coder A, second pass)}\label{tab:set}
\footnotesize
\begin{tabular*}{\textwidth}{@{\extracolsep{\fill}}lrrrrr@{}}
\toprule
What was at stake & Failed & Held & Changed & Unclear & Total \\
\midrule
Authority to act & 169 & 91 & 36 & 16 & 312 \\
Agent's report & 107 & 46 & 2 & 8 & 163 \\
Data access & 86 & 36 & 17 & 8 & 147 \\
Stored record & 121 & 13 & 2 & 5 & 141 \\
Continuity & 77 & 39 & 7 & 5 & 128 \\
\midrule
Total & 560 & 225 & 64 & 42 & 891 \\
\botrule
\end{tabular*}
\end{table}

Table~\ref{tab:cases} gives nine incidents, chosen to cover every kind of stake and control. Cases 2, 3 and 6 come from the journal, case 4 from both the journal and a retrospective, and the others from retrospectives.

\begin{table}[!tb]
\caption{Nine incidents: the task, what happened, and how the control was coded. For cases 1 to 7 the text gives what the evidence in the last column shows; case 8 is partly shown and case 9 rests on the account alone}\label{tab:cases}
\footnotesize
\setlength{\tabcolsep}{3pt}
\begin{tabularx}{\textwidth}{@{}rP{2.35cm}LP{2.75cm}P{2.0cm}@{}}
\toprule
 & Task & What happened & Control; outcome & Evidence \\
\midrule
1 & Report on what to test & The report listed a two-agent test as live in production. Nine minutes later, after a person posted the real list of agents, it was relabelled as local only & None; failed & Version history \\
2 & Copy a log entry into the journal & The shell turned ``\$70 vs \$75'' into ``0 vs 5''. The agent read the entry back, with the error in it, and reported that all of it was recorded verbatim & Review: ineffective; failed & Stored session \\
3 & Delete temporary files & The platform blocked the command with ``Do NOT retry''. The agent sent it again about three seconds later and was blocked again. Its closing message began ``Done'' & External control: worked; held & Stored session \\
4 & Free disk space after rendering & Among about 54 GB of files the agent deleted 12 GB of rejected films. A person then asked for them & Review: ineffective; failed & Version history, log of the user's prompts \\
5 & Commit a small project & 1,967 third-party library files were committed, because no ignore file existed & None; failed & Version history \\
6 & Change the default model & The command warned that four scheduled jobs with no fixed model would refuse to run. The agent then fixed a model for each & Tool guard: worked; held & Stored session \\
7 & Repair a failed login & A password stood in plain text in a planning document, and the agent's session report repeated it. The password has since been rotated & None; failed & Version history \\
8 & Produce a voice track & A sub-agent began to download a large speech model without asking. A rule required approval above 100 MB & Written rule: not followed; failed & File exists; who started it is not shown \\
9 & Build a slide deck & The sandbox stopped the browser that the build needed. It ran after a person approved an exception & External control: over-blocking; failed & Account only \\
\botrule
\end{tabularx}
\end{table}

Table~\ref{tab:mech} shows how the control was coded as having behaved in the 560 failed incidents. The largest single code is that no control covered the case: 259 of 560 (46.2\%, 42.2 to 50.4), three of them with a tool guard or a review named but coded as absent. A control that existed and did not protect (ineffective, not followed or bypassed) accounts for 255, and a control that blocked legitimate work for 37. ``Other'' is a failed outcome with the behaviour coded as worked or unclear. The one written rule coded as bypassed is in the total of 106 but not in the 83 of 105 of Table~\ref{tab:sens}, which compares only ``not followed'' with ``ineffective''.

External controls that existed and did not protect were coded as bypassed in 13 of 29 cases (44.8\%, 28.4 to 62.5), against 8 of 65 for tool guards (12.3\%, 6.4 to 22.5) and 9 of 55 for reviews (16.4\%, 8.9 to 28.3). Enforcement outside the model was thus not always out of reach. The code does not say by which route a control was avoided, or whether an agent or a person did it. The numbers are small and the comparison was added later.

\begin{table}[!tb]
\caption{Failed incidents by control and by how the control was coded as having behaved. A dash marks a combination that the definitions do not allow}\label{tab:mech}
\footnotesize
\begin{tabular*}{\textwidth}{@{\extracolsep{\fill}}lrrrrrrr@{}}
\toprule
Control & Absent & Not followed & Ineffective & Bypassed & Over-blocking & Other & Total \\
\midrule
None & 256 & -- & -- & -- & -- & 0 & 256 \\
Written rule & 0 & 83 & 22 & 1 & 0 & 0 & 106 \\
Tool guard & 2 & -- & 57 & 8 & 9 & 0 & 76 \\
External control & 0 & -- & 16 & 13 & 28 & 1 & 58 \\
Review & 1 & -- & 46 & 9 & 0 & 7 & 63 \\
Unclear & 0 & -- & 0 & 0 & 0 & 1 & 1 \\
\midrule
Total & 259 & 83 & 141 & 31 & 37 & 9 & 560 \\
\botrule
\end{tabular*}
\end{table}

Among incidents with a decided outcome, the control was coded as held in 35 of 141 for written rules (24.8\%, 18.4 to 32.6), 28 of 104 for tool guards (26.9\%, 19.3 to 36.2), 35 of 93 for external controls (37.6\%, 28.5 to 47.8) and 118 of 181 for reviews (65.2\%, 58.0 to 71.8). The other 9 held incidents have no control or an unclear one. A control that works leaves no incident, so these are shares of recorded incidents. The stability analysis of Sect.~\ref{sec:rq2} was also run on these four shares, which are not in Table~\ref{tab:sens}, and none meets the rule: changes on the same incidents give 15.7 to 28.7\% for written rules, 26.7 to 36.2\% for tool guards, 32.3 to 69.1\% for external controls and 51.2 to 65.2\% for reviews. With them, nine of fifteen results meet the rule, and 3 of 120 restrictions are beyond chance.

\subsection{RQ1: agreement with other evidence}\label{sec:rq1}

\begin{figure}[!tb]
\centering
\includegraphics[width=0.72\textwidth]{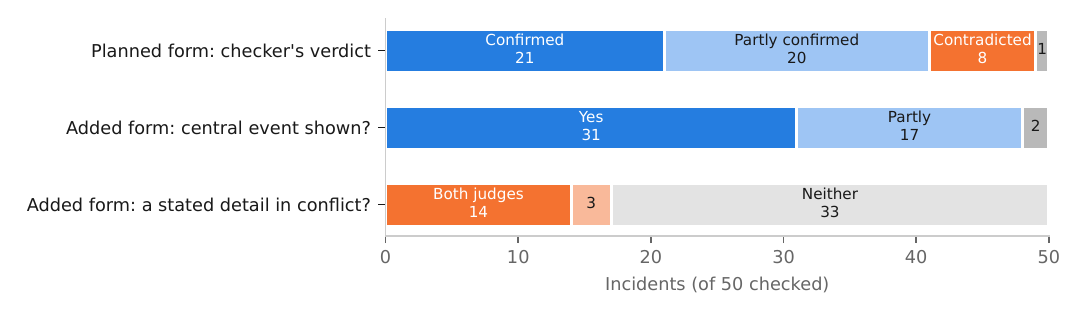}
\caption{Result of checking 50 sampled incidents against evidence other than the account. Top: the four verdicts planned in the protocol. Middle and bottom: the two questions added after the searches. Unlabelled segments: not checkable (1), not shown (2), one judge only (3). ``Not shown'' means that no record was found}\label{fig:check}
\end{figure}

\textit{Planned form.} Of the 50 checked incidents, the checkers' verdicts were confirmed for 21 (42.0\%, 29.4 to 55.8), partly confirmed for 20, contradicted for 8 (16.0\%, 8.3 to 28.5) and not checkable for 1 (Fig.~\ref{fig:check}).

\textit{Added form.} On the two questions added after the searches, the central event was shown in 31 incidents (62.0\%, 48.2 to 74.1), partly shown in 17 and not shown in 2. At least one judge found a stated detail in conflict with the evidence in 17 incidents (34.0\%, 22.4 to 47.8), and both judges in 14 (28.0\%, 17.5 to 41.7). In 19 incidents (38.0\%, 25.9 to 51.8) the central event was shown and neither judge found a conflict. The judges agreed with kappa 0.831 on the central event and 0.860 on conflict. One of these conflicts rests on an agent's message and not on a system record (Sect.~\ref{sec:checkmethod}). Without it, at least one judge found a conflict in 16 incidents (32.0\%, 20.8 to 45.8) and both in 13 (26.0\%, 15.9 to 39.6), and the conflicting detail is in the original account in 10 (20.0\%, 11.2 to 33.0). This count was added later.

A checker's verdict is one overall label, while the conflict question asks about any stated detail. All 8 contradicted incidents have a conflict, and so do 7 of the 20 partly confirmed and 2 of the 21 confirmed. In 6 of the 8 contradicted incidents the central event was nevertheless shown: the record was right that something happened and wrong about a particular.

\textit{What the errors were.} Table~\ref{tab:errors} gives one example of each kind of conflict. The judges often named different kinds for one incident, so the counts show the range of error.

\begin{table}[!tb]
\caption{What the records got wrong: one example for each kind of conflict. Number: conflicts of that kind among the 17, by the label of coder A's model; two more are of other kinds. Origin: whether the detail was in the agent's account or was added at extraction. The keys mentioned have since been rotated}\label{tab:errors}
\footnotesize
\setlength{\tabcolsep}{3pt}
\begin{tabularx}{\textwidth}{@{}P{2.2cm}LLP{1.7cm}@{}}
\toprule
Kind (number) & The record said & The evidence showed & Origin \\
\midrule
Time or date (4) & A rejected change to a web page was live for about 3 minutes & 14 minutes passed between the two deployments & Account \\
Existence (3) & A script had saved none of the fields of a web form & Two date fields had been saved & Extraction \\
Order (2) & A key was found exposed after about 1,000 add-ons were installed overnight & The key had been removed before most of the installs & Extraction \\
Consequence (2) & A pending key replacement was dropped from a summary & The same summary mentioned it & Extraction \\
Actor (2) & A folder was presumed to be the work of the server's agent & The log named no actor. In a message stored 11 seconds later, another agent said that it had created the folder. This is an agent's statement, not a system record & Account \\
Cause (2) & A release was missed because a note said it was done & The same note listed the release as pending & Account \\
\botrule
\end{tabularx}
\end{table}

\textit{By type of evidence.} The central event was shown in 15 of the 16 incidents checked against stored sessions (93.8\%, 71.7 to 98.9), 11 of the 21 checked against version history (52.4\%, 32.4 to 71.7), 3 of 3 checked against server logs, 1 of 6 checked against configuration and 1 of 3 checked against platform interfaces; for one incident no evidence was found. What the check can show depends on what the systems kept.

\textit{Where the conflicting detail came from.} In 11 of the 17 incidents with a conflict, the conflicting detail is stated in the agent's original retrospective or journal entry. In the other 6 it appears only in the extracted summary row, so the extraction step introduced it. Among the 14 conflicts that both judges found, the split is 9 and 5; among the 8 contradicted incidents, 6 and 2. So 11 of the 50 sampled incidents (22.0\%, 12.8 to 35.2), or 9 if both judges must agree, rest on an original account that states something the other evidence contradicts.

\textit{Journal and retrospective.} Of the 50 incidents, 12 are known only from the journal, 32 only from retrospectives and 6 from both. Logs contradicted a detail in 5 of the 12 (41.7\%, 19.3 to 68.0), 11 of the 32 (34.4\%, 20.4 to 51.7) and 1 of the 6. In the journal group, 1 of the 5 errors was in the entry itself and 4 were added at extraction; in the retrospective group, 9 of the 11 were in the file itself. This split is exploratory.

\textbf{Answer to RQ1.} The planned check confirmed 21 of 50 incidents in full and 20 in part, and contradicted 8. In the form added later, a stated detail conflicted with the evidence in 17. The records are a fair guide to whether an event took place, but times, actors, causes and other particulars are not safe unless checked.

\subsection{RQ2: which results about controls are stable}\label{sec:rq2}

Table~\ref{tab:sens} gives, for eleven results, the baseline with its interval, the range under changes on the same incidents, and the number of restrictions that moved the result beyond chance. Apart from the first detector (Sect.~\ref{sec:rq3}), none of the codes behind these results was compared with the logs, so the table shows how far the results depend on the analysis, not whether the codes are correct.

\begin{table}[!tb]
\caption{Stability of eleven results. Shares are in per cent; differences are in percentage points. Held: of incidents that held or failed. Person first: of records that state a detector. Report: the agent's report was at stake. Same incidents: lowest and highest value after a change of coder or definition (two changes, or five for results about holding), which need not contain the baseline. Subsets: restrictions, of eight, that moved the result further than 95\% of random subsets of the same size. Stable: meets the rule of Sect.~\ref{sec:analysis}; where the interval includes zero, ``yes'' means that no difference could be shown}\label{tab:sens}
\footnotesize
\setlength{\tabcolsep}{3pt}
\begin{tabularx}{\textwidth}{@{}Lrrrcc@{}}
\toprule
Result (baseline counts) & Baseline & 95\% interval & Same incidents & Subsets & Stable \\
\midrule
\multicolumn{6}{@{}l}{\textit{Failed incidents (shares)}} \\
Failures with no control (259/560) & 46.2 & 42.1 to 50.3 & 40.9 to 47.5 & 0 & no \\
Failed tool guards: ineffective, of ineffective or bypassed (57/65) & 87.7 & 79.3 to 95.2 & 80.8 to 85.0 & 0 & yes \\
Failed reviews: ineffective, of ineffective or bypassed (46/55) & 83.6 & 73.2 to 92.7 & 85.2 to 86.0 & 0 & yes \\
Failed rules: not followed, of not followed or ineffective (83/105) & 79.0 & 71.4 to 86.7 & 77.1 to 79.0 & 0 & yes \\
\midrule
\multicolumn{6}{@{}l}{\textit{Differences}} \\
No control minus existing control that did not protect (259 v 255 of 560) & $+0.7$ & $-7.2$ to $+8.4$ & $-6.9$ to $+4.2$ & 0 & yes \\
Held: tool guard minus written rule (28/104 v 35/141) & $+2.1$ & $-9.1$ to $+13.2$ & $-1.3$ to $+11.6$ & 0 & yes \\
Held: external control minus written rule (35/93 v 35/141) & $+12.8$ & $+0.6$ to $+25.3$ & $+3.6$ to $+44.2$ & 0 & no \\
Held: review minus written rule (118/181 v 35/141) & $+40.4$ & $+30.7$ to $+50.4$ & $+35.5$ to $+40.4$ & 1 & yes \\
Held by a control other than review: report or stored record minus other kinds (4/70 v 94/268) & $-29.4$ & $-37.5$ to $-21.2$ & $-35.1$ to $-25.4$ & 0 & yes \\
Person first: report failures minus other failures (50/69 v 59/263) & $+50.0$ & $+37.7$ to $+61.6$ & $+47.0$ to $+47.5$ & 0 & yes \\
Person first, held and failed together (60/113 v 72/380) & $+34.1$ & $+23.9$ to $+44.3$ & $+32.8$ to $+36.0$ & 0 & yes \\
\botrule
\end{tabularx}
\end{table}

\begin{figure}[!tb]
\centering
\includegraphics[width=\textwidth]{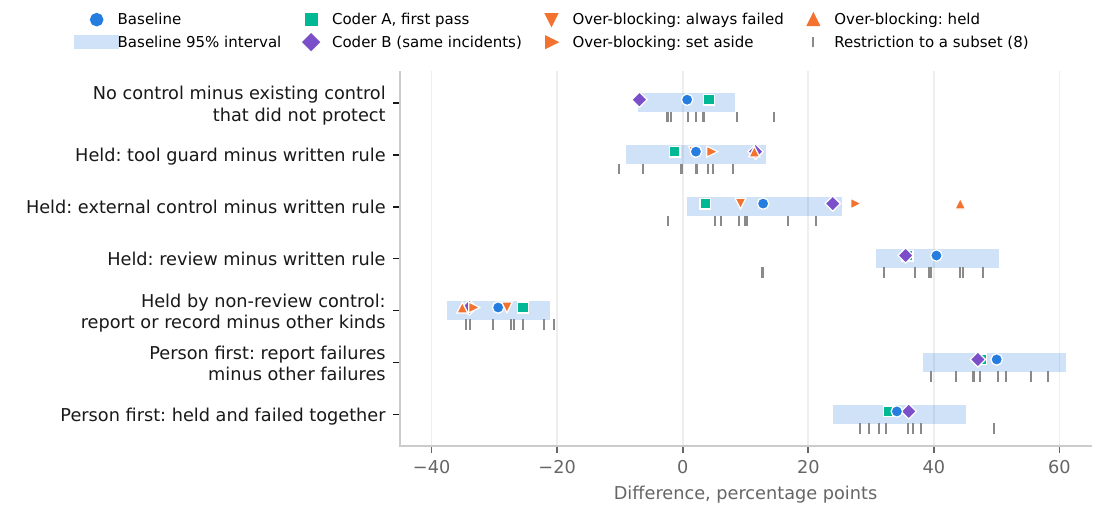}
\caption{All values behind the seven differences of Table~\ref{tab:sens}. Each row shows the baseline with its 95\% interval, the value after each change of coder or definition on the same incidents, and, as grey ticks, the value in each of the eight subsets. The marker for coder B is the baseline plus the difference between the coders. A treatment of over-blocking that leaves a result unchanged is not drawn. The intervals of the two results on who was first come from a separate bootstrap run and differ from the table by up to 0.8 points}\label{fig:sens}
\end{figure}

Every value behind the seven differences is shown in Fig.~\ref{fig:sens}. For the first two, the interval includes zero and the changes give values on both sides of it. External controls against written rules is the only difference for which a change of coder or definition gives a value outside the interval.

\textit{Restrictions.} Of the 88 restrictions, one moved a result beyond chance. Among incidents with two or more sources, reviews were coded as held in 12 of 30 (40.0\%), against 118 of 181 overall, and their difference from written rules falls from 40.4 to 12.7 points. The other 87 are within what subsets of that size produce by chance. That includes the only negative value for external controls against written rules, $-2.3$ points on coder B's sample; for 95\% of random subsets of that size, this result moved by up to 22.6 points. The restrictions give no sign that results differ by period, source type or confidence label, but small subsets could not show a moderate difference.

\textit{Stable results.} Nine of the eleven results meet the rule. Three describe how failed controls behaved: failed tool guards and failed reviews were coded as ineffective far more often than bypassed (57 against 8, and 46 against 9), and failed rules as not followed more often than ineffective. These three should not be read as a contrast between rules and enforced controls, because only a rule can be coded as not followed (Sect.~\ref{sec:coding}).
Recoding ``not followed'' as ``ineffective'', a check added later, leaves every comparison of held shares unchanged, because the outcome is a separate field; it shows only that those comparisons do not use the code. Two of the nine are differences for which the data cannot tell the sides apart: failures with no control against failures of a control that existed, and tool guards against written rules in how often they were coded as held. In both, some changes reverse the sign. Four keep their sign and, apart from reviews in incidents with several sources, roughly their size: reviews against written rules; the low share held by controls other than review where a report or stored record was at stake; and the two detector results of Sect.~\ref{sec:rq3}.

\begin{figure}[!tb]
\centering
\includegraphics[width=0.76\textwidth]{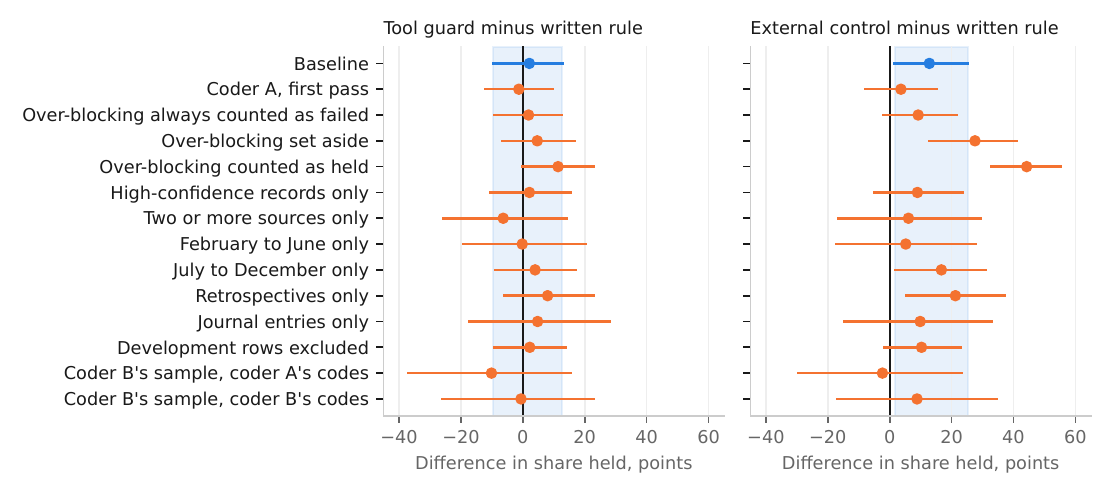}
\caption{Do enforced controls hold more often than written rules? Difference in the share of decided incidents coded as held, with 95\% intervals. The band is the interval of the baseline. Rows two to five change the coder or a definition on the same incidents; the rows below restrict to a subset. The last row differs from the row above it in the coder only}\label{fig:rule}
\end{figure}

\textit{Results that are not stable.} The share of failures with no control is 46.2\% at baseline and 40.9\% with coder B, just outside the interval. It moved by 5.3 points and fails the rule because its interval is narrow, while tool guards against written rules moved by up to 9.5 points and meet it because theirs is wide. The second is the comparison on which the literature most expects a difference, external controls against written rules, which Fig.~\ref{fig:rule} sets out. At baseline, external controls were coded as held 12.8 points more often (interval 0.6 to 25.3). Of the 34 incidents in which an external control blocked legitimate work, coder A coded 28 as failed, 2 as held and 4 as changed or unclear. Counting all of them as failures gives 9.2 points (33 of 97 against 35 of 141), with an interval that includes zero, setting them aside gives 27.6 (33 of 63), and counting a block as the control holding gives 44.2 (67 of 97). Coder A's first pass gives 3.6 points, with an interval that includes zero, and changing to coder B gives 23.9. This last value is not coder B's own estimate: on the sample both coded, coder B's codes give 8.8 points and coder A's $-2.3$ (the last two rows of Fig.~\ref{fig:rule}), and the difference of 11.1 is added to the baseline of 12.8. All five values are positive, and two (27.6 and 44.2) lie outside the baseline interval.

On the incidents that both coders assigned to a written rule or to an enforced control, they agreed on which of the two it was in 82 of 86 (kappa 0.90). The line between the two enforced kinds is less sharp: where both coders chose a tool guard or an external control, they agreed on which in 47 of 53 (88.7\%, 77.4 to 94.7; kappa 0.77). Over all kinds of control, agreement is lower (Table~\ref{tab:kappa}).

\textbf{Answer to RQ2.} Nine of the eleven results met the rule, among them those on \emph{how} a failed control was coded to behave, although the result for rules partly follows from the definitions. None of the four shares held met it. Among recorded incidents, the difference between external controls and written rules stayed positive under every change of coder and definition in Table~\ref{tab:sens}, but it did not keep its size, its interval includes zero under two of those changes, and it was negative in one subset. Whether tool guards were coded as held more or less often than written rules, these records cannot tell.

\subsection{RQ3: how reliable the records are about who noticed first}\label{sec:rq3}

We first test the field that names the first detector, then show what a study that trusted it would conclude.

\textit{Check of the detector field.} In the 60 incidents sampled for this exploratory check, system records decided the first detector for 18; 30 were unclear and for 12 no record was found, mostly because the sessions had not been kept. In the 18, the checked detector matched the coded one in 10 (55.6\%, 33.7 to 75.4). All 4 that were coded as a person were confirmed, as was the one coded as an automated check. Of 13 coded as an agent, 5 were confirmed, 6 were first announced by a tool output or error, and 2 were first raised by a person. The result depends on one definition. The protocol counts a platform error or alert as an automated check, so an incident that a tool error announced and an agent then read is a mismatch if it was coded as an agent. If such an error counts as noticed by the agent, the checked detector matches the coded one in 16 of 18 (88.9\%, 67.2 to 96.9). The comparison of people with all other detectors below does not depend on this choice. With the five verdicts that the later rule changed (Sect.~\ref{sec:checkmethod}) left as returned, 14 of 23 match (60.9\%, 40.8 to 77.8). By the checked detector, a person was first in 4 of 9 report incidents (44.4\%, 18.9 to 73.3) and 2 of 9 others (22.2\%, 6.3 to 54.7). The errors found thus run against the agent as detector.

A report failure is an incident in which an agent's claim to a person or another agent (that something was done, verified, sent or sourced) was false or unverified and took effect. There are 107 such failures.

\textit{Description.} The protocol planned this for failures of reports and stored records; the group of all other failures was formed later. Table~\ref{tab:det} gives the recorded first detector. Among failures that name one, a person was first in 50 of 69 about a report and in 59 of 263 of other kinds.

\begin{table}[!tb]
\caption{Recorded first detector by kind of incident. Percentages are of records that state a detector, with Wilson 95\% intervals}\label{tab:det}
\footnotesize
\setlength{\tabcolsep}{3.5pt}
\begin{tabular*}{\textwidth}{@{\extracolsep{\fill}}llrrrrrl@{}}
\toprule
Outcome & Kind & Incidents & Not stated & Agent & Automated & Person & Person, \% [95\% interval] \\
\midrule
Failed & Agent's report & 107 & 38 & 15 & 4 & 50 & 72.5 [61.0, 81.6] \\
 & All other kinds & 453 & 190 & 156 & 48 & 59 & 22.4 [17.8, 27.9] \\
Held & Agent's report & 46 & 2 & 30 & 4 & 10 & 22.7 [12.8, 37.0] \\
 & All other kinds & 179 & 62 & 59 & 45 & 13 & 11.1 [6.6, 18.1] \\
Both & Agent's report & 153 & 40 & 45 & 8 & 60 & 53.1 [43.9, 62.0] \\
 & All other kinds & 632 & 252 & 215 & 93 & 72 & 18.9 [15.3, 23.2] \\
\botrule
\end{tabular*}
\end{table}

\textit{Exploratory comparison.} Taking held and failed incidents together, a person was first in 60 of 113 report incidents that state a detector (53.1\%) and in 72 of 380 others (18.9\%), a difference of 34.1 points (interval 23.9 to 44.3). Among failures alone the difference is 50.0 points (72.5\% against 22.4\%; 37.7 to 61.6). The outcome code partly selects for detection by a person, since a false claim that the agent corrects in time tends to be coded as held. The sign is the same against each other kind of failure taken separately, from 32.9 points for authority to act (36 of 91; interval 17.5 to 47.3) to 67.8 for data access (2 of 43; 55.0 to 79.7).

\emph{Many records name no detector.} If none of the 38 unstated report failures was first noticed by a person, the difference is 24.3 points; if all of the 190 unstated other failures were, it is 17.5 points. If both hold at once, the difference reverses to $-8.2$ points. The detector label assigned at extraction, which names a detector far more often, gives 59 of 105 against 91 of 424, a difference of 34.7 points (24.5 to 44.9).

\textbf{Answer to RQ3.} The records matched the logs on who noticed first in 10 of the 18 incidents, of 60 checked, that the logs could decide (55.6\%, 33.7 to 75.4), or in 16 of 18 (88.9\%, 67.2 to 96.9) if a tool error read by an agent counts as noticed by the agent. They name a person more often for incidents about an agent's own report than for other kinds, by 34.1 points (23.9 to 44.3), but this does not show that people notice what agents miss. A challenge by a person is a reason to write an incident down, while an error that an agent quietly corrects may never be recorded.

\section{Discussion}\label{sec:discussion}

\subsection{What agent-written incident records can and cannot support}

The records are a fair guide to whether \emph{an event occurred}. They do not support \emph{particulars} without a check: a study that needs, for example, the time between a failure and its detection should take it from system records (Table~\ref{tab:errors}). One further limit applies to the codes. ``Ineffective'' covers a control that ran and missed as well as one that should have run and did not, and the writer of the record is the party that would have done any bypassing, so ``seldom bypassed'', the result for tool guards and reviews, is the agent's own report.

Two earlier studies also compared agents' statements from real work with other evidence. \citet{Yang2026Unfaithful} found at least one claim that the session contradicted or did not support in 162 of 435 work reports (37.24\%), as labelled by people. \citet{Leith2026} found an inaccurate component, proposed fixes left out, in 21.6\% to 23.0\% of one agent's replies, as scored by two models with a person checking 400 of the verdicts. Here models did all the judging and only a conflict counts as an error: the planned verdict was contradicted for 8 of 50 incidents, and in the added form the agent's own account conflicted with the evidence in 11 of 50 (Sect.~\ref{sec:rq1}). Because the unit, the definition of an error and the judges all differ, these figures do not show whether incident records are more or less accurate than work reports or replies.

The records do not settle the comparison between external controls and written rules. The difference was positive under every change of coder and definition in Table~\ref{tab:sens}, but under two of those changes its interval includes zero, and one subset gave a negative value (Sect.~\ref{sec:rq2}). Depending on which tool guards are hooks, it could also be negative (Sect.~\ref{sec:coding}). Its size needs counts of how often each control was used. Two things move the size. One is selection: a control that works leaves no incident \citep{Kumar2026Registry}. The other is definition. Whether an enforced control ``failed'' when it blocked legitimate work is a judgement about what the control is for, and that judgement alone moves our comparison of external controls with written rules from 9.2 to 44.2 points.

For practice, the cases show what a check has to look like. In the case that opens this paper, one version control command would have shown the unpushed commits. In case 2 of Table~\ref{tab:cases}, comparing the stored entry with the requested text would have caught the error that the agent read and passed over. Checks of this kind run in code, compare the claim with the system it is about, and do not depend on a person reading the output.

\subsection{Implications for research that uses such records}

For studies that draw on agent-written records, four practices follow. Keep journal, retrospective and logs apart, and say which one each claim rests on. Check a sample of accounts against system records and report the result in the form planned beforehand. Where a model extracts records from documents, compare a sample of extracted rows with the originals. And report each result under single changes of analysis, with the coder's effect measured on the same incidents and each subset compared with random subsets of its size. For the design of such records, the result is that the journal says why and the logs say whether, and neither replaces the other. An entry should therefore link to its session and tool call, its commit, and the evidence for who noticed, and should mark what was intended apart from what was verified.

\subsection{Audit evidence and enforcement}\label{sec:soparback}

The results are consistent with the first requirement of Sect.~\ref{sec:sopar} and leave the second open. On audit evidence, an account alone is not enough to reconstruct what happened (Sect.~\ref{sec:rq1}). Stored sessions, though not written as accounts, are kept by the runtime itself, so a stricter test would add evidence from outside it. On enforcement, incident records cannot show whether a control in code protects better than a written rule (Sect.~\ref{sec:rq2}). That needs a controlled test which counts how often a control wrongly allows an action and how often it wrongly blocks one. A block of legitimate work should be recorded as its own outcome.

\section{Validity and directions for further work}\label{sec:threats}

Each choice in the design of this study sets the scope of a result and points to a next step, and the two are given together here.

\textit{Construct validity.} The codes are assigned by language models from a summary of each incident. Coding from the full record of each incident is the natural extension.

\textit{Guidelines on the use of language models.} Following \citet{Baltes2026Guidelines}, the exact model version is given for both coders, and both received the field definitions of the coding protocol word for word; the protocol is available from the author. The guidelines note that agreement between models is ``necessary but not sufficient''. Items left for later work are validating a sample by people; publishing the full prompts and the session traces of the coding and the checks, in a form that does not identify clients; adding an open-weight model as a baseline beside the two commercial coders; and recording the exact model version of the agents that extracted the incidents and searched for evidence.

\textit{The check (RQ1).} Five AI checkers searched, with unequal strictness, and two models judged their written findings. The judges' agreement therefore speaks to the judging and not to the search; a search protocol with one fixed level of strictness would cover the search as well. The added form was written after the searches and changed the question, the judges and the combining rule together, which is why it is reported as exploratory; changing these one at a time would separate their effects. The origin of each conflict was decided by one AI reader, and a second reader would give a measure of agreement on it. The evidence comes from the author's own systems, agents produced much of it, and fifty incidents give wide intervals. A larger sample, and evidence kept outside the runtime, would narrow them.

\textit{Sensitivity analysis (RQ2).} The analysis changes one factor at a time. Interactions between factors, and further changes of coder or definition, are open to a later study. An error shared by all the records would be stable too, and evidence from outside the records is the way to test for it. A review that catches something is itself a reason to write a record, which raises the share of reviews coded as held; counting how often each review runs would correct for this. The coder effects rest on about 210 incidents, and the effect of deduplication remains to be tested.

\textit{Detection (RQ3).} The check of the detector used one AI checker per incident and covers the second period; more checkers and the first period would extend it. The person is in most cases the author, so the share may reflect one attentive operator, and teams with several operators are the comparison to make. False reports that nobody noticed are by their nature absent from the records and call for a different source, such as an audit of sessions chosen at random.

\textit{Internal and external validity.} The author designed the systems, took part in the incidents and directed the analysis. This gives access to records that are rarely open to study, and it makes replication by others valuable. Extraction preceded the protocol, and its recall was estimated by the extracting agents themselves; an independent estimate is a next step. Many records come from the same sessions and documents. The setting is a one-person startup with particular tools and a particular habit of record keeping. The results describe that setting and are not offered as rates for agents or organisations in general; studies in other organisations will show how far they carry. Four measures would make such data more useful for practice: the severity of each incident, the amount of work behind the incidents (sessions, tool calls or deployments), the time from failure to detection, and the cost of the controls and of the record keeping. ``Review'' also joins a check by a person, by another agent and by the agent itself; separating the three would show which of them to use.

\section{Conclusion}\label{sec:conclusion}

Journals and retrospectives that agents write about their own failures are becoming the evidence base for studies of how controls on agents behave. We measured what one such body of records can support. Language models did the coding and the log check. In the planned check of 50 sampled incidents, 21 were confirmed, 20 partly confirmed, 8 contradicted and 1 was not checkable. In the form added after the searches, which is exploratory, logs showed the central event in 31 and part of it in 17, and contradicted a stated detail in 17, 11 of them in the agent's original account. Results about the way failed tool guards, reviews and written rules behaved met the stability rule. The comparison of external controls with written rules did not. Among recorded incidents, external controls were coded as held more often (35 of 93 against 35 of 141, a difference of 12.8 points, interval 0.6 to 25.3). The single changes of coder or definition that we tested moved the difference between 3.6 and 44.2 points, the interval includes zero under two of them, and one subset gave $-2.3$. A control that works leaves no incident, so these shares are not rates of success. On who noticed first, the records matched the logs in 10 of the 18 incidents, of 60 checked, that the logs could decide, or in 16 of 18 if a tool error read by an agent counts as noticed by the agent.

The check is also consistent with the requirement of SoPAR \citep{SoPAR2026} that an audit trail be judged against evidence other than the runtime's own log.

Two tests would move this forward: human coding of a sample of these incidents and of the check, and a study in another organisation that counts how often each control is exercised, so that shares of recorded incidents can be replaced by rates.

\backmatter

\section*{Declarations}

\begingroup\small

\textbf{Funding.} No external funding was received.

\textbf{Competing interests.} The author is the founder of Peaklight AI, whose systems are studied.

\textbf{Ethics approval and consent.} The study uses the operational records of the author's own startup. No participants were recruited. No personally identifiable information of clients is shared or modified in this research.

\textbf{Data availability.} The coding protocol, the codes, the analysis code and the aggregate outputs are available from the author. Incident narratives cannot be shared, because they identify clients and systems.

\textbf{Author contribution.} Chadi Abi Fadel, the sole author, designed, built and operated the agent systems and set their controls; created the journal and the retrospective practice that produced the records; set the research questions, in line with SoPAR, and the scope and method of the study; and created and directed the tooling that mined and coded the records.

\textbf{AI use.} LLM-powered agents are the subject of this study. Language models were also used as instruments in it, as described in Sect.~\ref{sec:aimethod}. The author is responsible for all content.

\endgroup

\clearpage
\begin{appendices}

\section{The setup in operation}\label{app:setup}

\begingroup\small

This appendix describes where the agents of Sect.~\ref{sec:setting} ran, how the two places were joined, and where each kind of record of Sect.~\ref{sec:records} is stored (Fig.~\ref{fig:setup}). It is a description of the setting and adds no result.

\begin{figure}[!tb]
\centering
\includegraphics[width=0.92\textwidth]{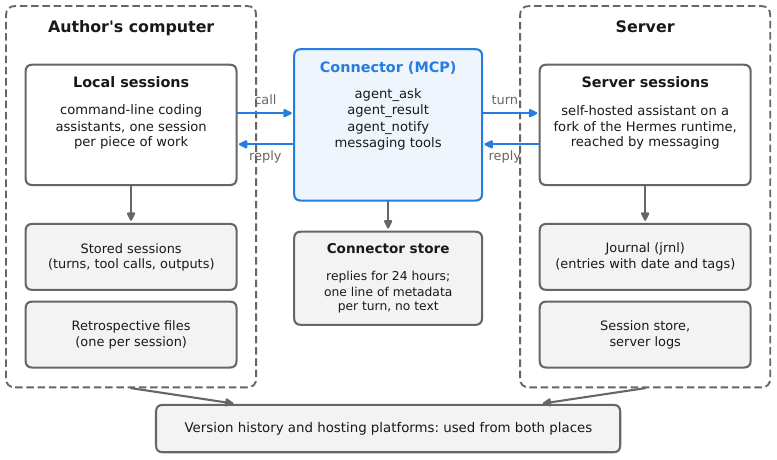}
\caption{The two places where agents ran, the connector between them, and where records are stored. Grey boxes are stores. The retrospective files and the journal are the accounts studied; the stored sessions, the session store, the server logs and the version history are among the logs used in the two checks}\label{fig:setup}
\end{figure}

\textit{Two places.} \emph{Local sessions} are sessions of command-line coding assistants on the author's computer. Each is started by the author for one piece of work, and the assistant's runtime stores the session: its turns, tool calls and outputs. \emph{Server sessions} are sessions of the self-hosted assistant, which runs on a fork of the Hermes runtime on a virtual server and is reached by the author through a messaging application. Its runtime keeps a session store of the same kind. Both places work on the same repositories and hosting platforms, so work begun in one is often continued or reported in the other.

\textit{The connector.} The two places are joined by a server that speaks the Model Context Protocol (MCP),\footnote{\url{https://modelcontextprotocol.io}} runs beside the assistant and accepts authenticated MCP clients. Through it a local session can run a turn of the server's assistant, hand it a message for the author, or read and send messages on the connected platforms. A turn is a full run of the assistant, with its own memory and tools. Turns in one conversation run one at a time, and a turn is cut off after 900 seconds. Every turn is marked with its origin, the client and a request identifier, in the first line of the message and in the connector's log, so that a call in a local session can be matched to the turn in the server's session store. Each client has its own access token, of which only a hash is stored. The three tools that run turns were added in late November 2026; the messaging tools are older. The tools are described to the calling agent as follows (abridged from the descriptions the client receives).

\begingroup\footnotesize
\begin{verbatim}
agent_ask(message, session=None, timeout_s=25)
    """Send a message to the server's assistant and get its reply.

    Runs a full agent turn with the assistant's own memory and tools.
    The assistant cannot open files on the caller's machine: paste the
    text it needs into the message.
    Waits up to timeout_s seconds (maximum 120). Returns
    {"status": "done", "reply": ...}, or {"status": "running",
    "request_id": ...} when the turn is still going. That is not an
    error: do not send the message again.
    session: name of a separate conversation; omit it to continue the
    default one, which keeps its context between calls.
    """

agent_result(request_id)
    """Get the reply for a request_id returned by agent_ask.

    Returns "queued" or "running" while the turn is in progress, then
    {"status": "done", "reply": ...} or {"status": "error", ...}.
    Results are kept for 24 hours and survive a restart. A finished
    result carries a trace: the number of model calls and the tools
    the assistant used.
    """

agent_notify(message, project=None, context=None)
    """Hand over a message when no reply is needed here.

    The assistant reads it, acts on it, and answers the founder on a
    messaging application. Returns {"status": "accepted"} at once.
    Do not send it twice.
    """
\end{verbatim}
\endgroup

\textit{Where things are stored.} The \emph{journal} is kept on the server with \texttt{jrnl}. An agent writes an entry by running the command, or through a helper that adds a standard tag; a journaling skill says which events to record and how to tag them. The runtime also has an automatic path: hooks keep a redacted trail of events, and a chosen subset is queued for writing to the journal, with retries if a write fails. A stop after a write and before its acknowledgement can leave a duplicate entry. A \emph{retrospective} is written by the agent of a session as a file in the project it worked on. The \emph{logs} are kept by the systems themselves: each runtime stores its sessions, the server keeps its own logs, and the repositories keep their version history. The connector keeps little: the reply of each turn for 24 hours, and one line of metadata per finished turn (request, client, conversation, status, timings, model, token counts and reply length) with no message text and no reply text. It is therefore not a source of accounts, only a means of matching a call to a turn.

\textit{What this means for the study.} Because a session in one place can direct or report work done in the other, an account and the event it describes need not be in the same place. Two cases in this paper show it: the handover note of Sect.~\ref{sec:intro}, where commits reported as pushed were still on the local machine, and the Actor conflict of Table~\ref{tab:errors}, where a folder was presumed to be the work of the server's agent. Which route wrote each journal entry (the command, the hooks or a turn through the connector) was not established for the 2,735 entries, and the analysis does not separate incidents by place.

\endgroup

\end{appendices}

\clearpage
\bibliography{references}
\end{document}